\documentclass[conference,onecolumn]{IEEEtran}
\usepackage{graphicx} 
\usepackage{biblatex}
\usepackage{hyperref}
\usepackage{comment}
\usepackage[a4paper,margin=2.75cm]{geometry}
\usepackage[table,xcdraw]{xcolor}
\begin{document}

\title{PQ-DNS over QUIC: An Empirical Analysis}


\author{\IEEEauthorblockN{Fokke Heikamp\footnotemark[1]\IEEEauthorrefmark{1},
Syed W. Shah\footnotemark[1]\IEEEauthorrefmark{1},
Je Sen Teh\IEEEauthorrefmark{1}, 
Zubair Baig\IEEEauthorrefmark{1},\\
Robin Doss\IEEEauthorrefmark{1},
Dongxi Liu\IEEEauthorrefmark{2}, and
Warren Armstrong\IEEEauthorrefmark{3}}
\IEEEauthorblockA{\IEEEauthorrefmark{1}Deakin University, Geelong, Australia\\ Corresponding Authors: \{f.heikamp, syed.shah\}@deakin.edu.au }
\IEEEauthorblockA{\IEEEauthorrefmark{2}Data61 CSIRO, Marsfield, Australia}
\IEEEauthorblockA{\IEEEauthorrefmark{3}Quintessence Labs, Canberra, Australia}}

\maketitle
\footnotetext[1]{Both authors contributed equally.}

\begin{abstract}
DNSSEC, the security extension of DNS, will suffer from a `maximum message size issue' once NIST's newly selected post-quantum digital signature algorithms are adopted. 
This could slow resolution when the standard DNS protocol with TCP fallback is used and significantly increase the proportion of queries over TCP. Additionally, unlike conventional DNS, the Internet community is increasingly leaning toward encrypted DNS, especially between resolvers and authoritative servers. In light of these two issues, we investigate DNS over QUIC (DoQ) as a solution for the post-quantum era. To do this, we built a custom testbed with QUIC support while ensuring a quantum-safe state. We then deployed our testbed on AWS across different geographic locations, simulating a real-world DNS infrastructure, and conducted comprehensive data collection and analysis under different settings and modes. Our investigation shows that DoQ with 0-RTT offers benefits over standard DNS with TCP fallback and leads to 43-57\% faster resolution when hybrid signatures are used in DNSSEC. Similarly, with UDP-DoQ, the resolution time with hybrid signatures stays within 4 - 5 ms of what was observed with classical signatures or vanilla DNS (i.e., without DNSSEC). This demonstrates DoQ's efficacy for the post-quantum era in terms of resolution time. However, this advantage comes with CPU overhead that may be partly due to faster resolution over QUIC. Further investigation is needed to pinpoint the exact cause and devise an appropriate remedy for optimising the CPU usage.     
\end{abstract}

\section{Introduction}
\label{intro}

The Domain Name System (DNS) is one of the cornerstones of the Internet's infrastructure. Because it translates domain names (e.g., example.com.au) into corresponding IP addresses (e.g., 192.1.1.1), the built-in security of this process is of utmost importance, as any weakness can expose users to attack. 
This security is offered by DNS's security extension, DNSSEC, among other mechanisms.
DNSSEC leverages cryptographic digital signatures to establish the authenticity and integrity of received responses that offer mitigation against DNS attacks, such as cache poisoning and manipulation~\cite{goertzen_post-quantum_2022}.

The standard DNS(SEC) that exists today leverages classical signature schemes, such as RSA and ECDSA ~\cite{goertzen_post-quantum_2022}. However, these schemes are deemed vulnerable to cryptographically relevant quantum computers using Shor's algorithm ~\cite{Shor_1997}. Additionally, the recent concerns about AI attacks on classical cryptographic algorithms diminish confidence in these algorithms, prompting the NSA to issue advice to immediately adopt post-quantum cryptography \cite{AIbreakthrough}.
To facilitate this migration, the National Institute of Standards and Technology (NIST) has already selected several post-quantum signature algorithms such as ML-DSA, SLH-DSA, and FN-DSA \cite{NIST_Standard}. The key attribute of these new algorithms is that they can run on classical computing devices while resisting attacks perpetrated through quantum computers. 
While these new algorithms offer an opportunity to prepare for a post-quantum Internet, their downside is that they are relatively new and thus have not undergone the prolonged security analysis that their classical counterparts have been subjected to. Additionally, the signatures of all these new algorithms and the public keys of most of them (two out of three standardized schemes) are significantly larger than those of classical algorithms. This creates downstream problems in important Internet protocols such as DNSSEC, as the response messages often exceed the limit of 1232 bytes for DNS over UDP. Using DNS over TCP is an option; however, the connection overhead makes it a less optimal choice for post-quantum DNS \cite{CircleID}. Furthermore, DNS over TCP is not always supported by resolvers or name servers, and mostly it is used as a fallback, leading to an additional round trip \cite{goertzen_post-quantum_2022}.

In view of the aforementioned issues, DNS for the post-quantum era needs to be optimised such that these new algorithms do not adversely impact the address resolution process, for example, in terms of resolution time, which is the most important aspect from an end user's perspective. While solutions have been proposed, such as \cite{MTL, goertzen_post-quantum_2022, rawatPostquantumDNSSECUDP2024} by modifying the existing standard DNS protocol, they mainly adopt UDP. Both DNS over UDP and DNS over TCP fallback are unencrypted, leading to privacy implications for users \cite{Kosek_DNS_QUIC}. As such, we aim to investigate both issues - i.e., large signatures and keys of post-quantum algorithms and users' privacy - concurrently.

For this purpose, we investigate DNS over QUIC (DoQ) for the post-quantum era and analyse how well it performs comparatively with other settings such as DNS over UDP (DoUDP), DNS over TCP (DoTCP), DNS over TLS (DoT), etc. While DoQ has been proposed in RFC 9250 \cite{rfc9250}, in terms of evaluation and deployment, it has only been adopted and investigated for the ``stub-to-recursive resolver" scenario, as in \cite{Kosek_DNS_QUIC}. RFC 9539 \cite{RFC9539} sets out the steps the DNS entities may take for deployment of encrypted recursive-to-authoritative DNS, with almost negligible adoption as indicated in \cite{ADoX}. For post-quantum DNS, DoQ needs to be analysed specifically for the ``recursive resolver to authoritative server" scenario, which is impacted by large signatures and public keys of newly selected post-quantum algorithms. DoQ is based on the UDP protocol and integrates TLS, which adds confidentiality. Theoretically, its features such as session resumption and 0-RTT can also aid in efficient resolution in post-quantum DNS.

The proposed investigation described above has multiple challenges. Firstly, we need a working testbed that is realistic and has QUIC support, as well as the options to switch between different settings such as DoQ, DoUDP, DoTCP, and DoTLS. Secondly, we also need support for PQC algorithms as well as hybrid signatures in our setup so that we can compare the impact of classical, post-quantum, and hybrid signatures on DNS resolution in various settings described above. Support for hybrid signatures is essential due to the relative infancy of post-quantum algorithms. It has been recommended that post-quantum signatures be used in conjunction with classical signatures for enhanced security rather than as a drop-in replacement for classical signatures \cite{ENSIA_Report}. Thirdly, we needed a realistic deployment of our testbed that mimics a typical DNS infrastructure and allows data collection with various settings (i.e., different transport protocols) and modes (i.e., different signature algorithms).

Therefore, in this work, we implement a custom testbed that is based on CoreDNS and has support for various settings including DoQ and that of post-quantum and hybrid signatures for analysis purposes. We then deploy our testbed on AWS and conduct extensive data collection and analysis to understand if it is possible to close the performance gap between PQC-enabled DNSSEC, pre-quantum DNSSEC (i.e., with classical signatures), and vanilla DNS (e.g., DNS without DNSSEC over UDP). 
Our results show that DoQ with hybrid signatures is $43-57\%$ faster than standard DNS when 0-RTT is enabled. Additionally, resolution time with DoQ and hybrid signatures stays within 4-5ms of what was observed for classical DNSSEC (i.e., with conventional signatures) and vanilla DNS (i.e., without DNSSEC), which is a significant improvement as compared with standard DNSSEC with TCP fallback. For the end-user, RTT is the most noticeable metric, so the results indicate that the end-user most likely will not notice any significant difference. Additionally, we also collected the
CPU and memory utilisation data. No difference in memory utilization was observed upon adopting DoQ compared to standard DNS. However, CPU load remains high for DoQ. This may be due to the faster resolution provided by QUIC, which necessitates better management if DoQ is to be utilized in resolver-to-authoritative-server interactions during the post-quantum era.

\subsection{Our Contributions}
Our contributions in this work are summarised as follows:
\subsubsection*{\textmd{Research Contributions}}
This work helps investigate the following research questions (RQs).
\begin{itemize}
    \item \emph{RQ \# 1:} Is DoQ a feasible alternative to standard DNS with TCP fallback for larger response messages between resolver and authoritative server(s) as expected in the post-quantum era? 
    \item \emph{RQ \# 2:} How does DoQ compare with other options such as DoUDP and DoTCP in terms of RTT, memory usage, and CPU load, and which performance metric should be optimised in DoQ if it is adopted for the post-quantum era?
    \item \emph{RQ \# 3:} Do hybrid signatures introduce significant overhead in RTT, CPU usage, or memory usage when QUIC is used between the resolver and the authoritative server?
\end{itemize}
\subsubsection*{\textmd{Technical Contributions}}
To answer the aforementioned research questions, this article makes the following technical contributions.
\begin{itemize}
    \item We develop a custom testbed that offers DoQ, DoUDP, DoTCP, and DoTLS support for resolver-to-authoritative-server scenarios. Our testbed also incorporates post-quantum and hybrid signature support for facilitating the empirical analysis. 

    \item We deploy our testbed on AWS such that it represents a typical DNS infrastructure and collect a comprehensive set of data in different modes and settings.

    \item We perform an in-depth data analysis and demonstrate the efficacy of DoQ (in 0-RTT mode) for the post-quantum era for the resolver-to-authoritative-server scenario in terms of resolution time and memory utilisation, albeit with CPU overhead.

    \item We make our implementation, testbed, and collected data publicly available on \href{https://github.com/mr-torgue/pqc-coredns-testbed}{GitHub}, for the wider research community for analysis and for adoption in future research works to facilitate a smooth transition to quantum-safe DNS.
\end{itemize}

\subsubsection*{Organisation}

 The rest of the paper is organised as follows. Section \ref{related_work} contains the related work and \ref{sec:background} presents the background information. Sections \ref{sec:evaluation_setup} and \ref{sec:methodology}, respectively, detail the evaluation setup and experimental methodology. Results and discussion are contained in Sections \ref{sec:results} and \ref{sec:discussion}, respectively, before making the concluding remarks in Section \ref{sec:conclusion}.

\section{Related Work}
\label{related_work}
Given the impending quantum threat, multiple prior works have analysed DNS for the post-quantum era. 
For example, \cite{goertzen_post-quantum_2022} and \cite{rawatPostquantumDNSSECUDP2024} evaluated UDP fragmentation for quantum-safe DNS. 
However, they only evaluated round-trip time as a performance metric and did not consider metrics such as CPU and memory utilization.
CPU and memory utilization determine the practicality of the protocol.
Likewise, authors in \cite{MTL} proposed a Merkle-Tree-based approach for PQ-DNSSEC. This approach focuses only on SLH-DSA. Similarly, \cite{rawat_quantum-safe_nodate} proposed a signatureless DNSSEC for the post-quantum era. However, the approach demands key decapsulation and HMAC on the fly, which may be an issue on busy nameservers. Additionally, none of these prior works consider encrypted DNS, which is the focus of this work.
While DNSSEC provides authenticity and integrity of DNS data, encrypted transports offer confidentiality instead; therefore, the two mechanisms are complementary rather than interchangeable~\cite{ADoX}.

Schutijser et al. ~\cite{schutijserTestbedEvaluateQuantumsafe} provide a testbed (PATAD) using PowerDNS.
However, no empirical analysis was provided. Similarly, Suela et al. ~\cite{suelaImplementingEvaluatingPostQuantum2025} implemented post-quantum cryptography in CoreDNS and experimented with the PQC algorithms.
They focus on signing/verification times, CPU usage, latency, and memory usage.
However, they do not consider alternative modes of transport, such as DoQ, and thus rely on TCP retransmission if a response exceeds the MTU limit.

In contrast to earlier work, we develop a testbed that allows switching between different settings and modes and conduct an in-depth analysis that reveals DoQ performance in a real-world setting and compares it with other available options. Prior research has shown that DoQ performs significantly better than DoT.
Kosek et al.~\cite{Kosek_DNS_QUIC} conducted DoQ analysis for the `client-to-resolver' scenario. According to their analysis, with the session resumption implemented, DoQ outperforms DoT and DoH by approximately 33\% in single-query response time, and approaches DNS over UDP with respect to round-trip time. Precisely, for a single query, DoQ falls short of DoUDP by about 50\% (DoT and DoH by about 66\%), yet as queries amortize over a reused connection, DoQ gets only about 2\% slower than DoUDP, and up to 10\% faster than  DoH. Notably, while all measured resolvers supported session resumption, none offered 0-RTT at the time of the study. 

To the best of our knowledge, the performance of DoQ has not been evaluated in conjunction with PQC, especially in the `resolver-to-authoritative server' scenario. 
As discussed before, PQC uses significantly larger keys and signatures, and thus warrants thorough testing in different settings and modes for address resolution in DNS.
The aforementioned gaps motivate our evaluation of DoQ with post-quantum cryptography.
A comparative overview of the related works is given in Table ~\ref{tab:related-work}.

\begin{table}[!htb]
    \centering
    \small
    \begin{tabular}{|p{8em}|p{8em}|p{8em}|p{8em}|p{10em}|}
        \hline
        \textbf{Work} & \textbf{Algorithms} & \textbf{Metrics} & \textbf{Approach} & \textbf{Remarks}  \\
        \hline
        Goertzen et al. \cite{goertzen_post-quantum_2022} &  PQC and Traditional & RTT & UDP Fragmentation & Focus on UDP fragmentation in lab-scale testing \\
        Rawat et al. \cite{rawatPostquantumDNSSECUDP2024} & PQC and Traditional & RTT & UDP Fragmentation & Focus on UDP fragmentation in lab-scale testing \\
        MTL \cite{MTL} & SPHINCS+ & X & Merkle Tree Ladder & Focused on one signature and does not consider encrypted DNS \\
        Rawat et al. \cite{rawat_quantum-safe_nodate} & PQC (signature + KEM) & RTT, Network Data & Signatureless & Demand multiple operations on the fly. \\
        Schutijser et al. ~\cite{schutijserTestbedEvaluateQuantumsafe} (PATAD) & PQC & X & X & Testbed only. \\
        Suela et al. ~\cite{suelaImplementingEvaluatingPostQuantum2025} & PQC & RTT, CPU, Mem, Net & DoUDP/DoTCP & Don't include hybrid signatures and focus only on UDP/TCP. \\
        Kosek et al.~\cite{Kosek_DNS_QUIC} & Traditional & RTT & DoQ, DoT, DoH & No PQC \\
        Our Work & Hybrid, PQC, and Traditional & RTT, CPU, Mem & DoQ, DoUDP, DoTCP, DoT & Focus on encrypted DNS, PQC,  and analyse multiple settings and modes \\ 
        \hline
    \end{tabular}
    \caption{Comparative Overview of Related Works}
    \label{tab:related-work}
\end{table}

\section{Background}

\label{sec:background}

\subsection{The QUIC Transport Protocol}
\label{subsec:quic}

QUIC, defined in RFC~9000~\cite{rfc9000} and RFC~9001~\cite{rfc9001}, is a connection-oriented transport protocol that integrates TLS.
Unlike the combination of TLS over TCP, QUIC runs on top of UDP and combines the transport and cryptographic handshakes into a single exchange.
A TCP connection secured with TLS~1.3 must first complete the TCP three-way handshake and then the TLS handshake, requiring two round trips before the first application data can be exchanged. With TLS~1.2, three round trips are needed, as mentioned in RFC 5246 ~\cite{rfc5246}.
QUIC, in contrast, establishes an encrypted connection in a single round trip, directly reducing connection latency.

Beyond faster connection establishment, QUIC multiplexes application data over independent streams within a single connection, offers loss detection, and congestion control \cite{rfc9000}.
Because streams are delivered in parallel, the loss of a UDP datagram only stalls those streams whose data it carried, rather than blocking the entire connection as in TCP, thereby eliminating transport-level head-of-line blocking.
Connections are identified by connection identifiers instead of the IP address and port tuple, which additionally allows a connection to migrate between network paths, for instance when a client changes networks~\cite{rfc9000}.

\subsubsection{Session Resumption and 0-RTT}
\label{subsec:resumption}

Session resumption enables clients and servers to reuse previously established session parameters, reducing handshake overhead.
In TLS~1.3, PSK-based resumption is the primary method which is often combined with (EC)DHE key exchange to retain forward secrecy~\cite{rfc9846}.
After a full handshake completes, the server sends one or more \texttt{NewSessionTicket} messages to the client.
Each ticket carries an opaque identity together with metadata such as the ticket lifetime. The corresponding pre-shared key (PSK) is derived from the resumption master secret of the original handshake and stored by the server under the ticket identity.
The client caches the ticket and, in a later handshake, presents its identity in the \texttt{pre\_shared\_key} extension, authenticating possession of the PSK with a binder value.
If the server accepts the ticket, the certificate exchange is skipped, and the handshake keys are derived from the PSK, which makes the resumed handshake both faster to compute and smaller on the wire than a full handshake.

Building on resumption, TLS~1.3 and QUIC support 0-RTT data - i.e., a resuming client encrypts application data under keys derived solely from the offered PSK and includes it in the first flight of the handshake~\cite{rfc9000}.
If both the server and the client accept 0-RTT data, a returning client can send and receive data without any handshake delay.
Because the client has talked to the server before and has stored the TLS session ticket, these mechanisms make it possible to exchange data within the first round trip.

\subsection{DNS over QUIC}
\label{subsec:doq}

Because of its security properties and improved performance over the TCP-based transports, QUIC has been proposed as a feasible transport protocol for DNS, called DNS over QUIC (DoQ), defined in RFC~9250~\cite{rfc9250}.
DoQ provides the same privacy protection as DoT, while exhibiting latency characteristics similar to classic DNS over UDP \cite{Kosek_DNS_QUIC}.
A DoQ connection is a regular QUIC connection negotiated with the ALPN token \texttt{doq}; by default, servers listen on UDP port~853.
Each DNS query is mapped to a separate bidirectional stream, preceded by a 2-octet length field as in DNS over TCP, and the DNS Message ID is set to zero because streams unambiguously correlate queries and responses.
As every transaction runs on its own stream, servers may process and return responses in parallel and out of order, and a single connection is not constrained by the 16-bit Message ID space.
Implementations must pad queries and responses to mitigate traffic analysis, and both clients and servers should reuse connections to amortize the connection setup cost.
Being a direct mapping, DoQ further avoids the HTTP layer overhead incurred by DoH, which makes it a natural fit not only for the stub-to-recursive scenario, but also for recursive-to-authoritative queries and zone transfers~\cite{RFC9539,rfc9000,rfc9001}.

\section{Evaluation Setup}
\label{sec:evaluation_setup}
This section presents the details of our testbed implementation and deployment for empirical analysis.

\subsection{Testbed Implementation}
DoQ has been incorporated into numerous commercial-grade DNS software packages such as CoreDNS.
From an implementation standpoint, CoreDNS typically only supports the receiving functionality for DoQ, meaning that it will not initiate queries or requests using DoQ, thereby creating issues for the complete end-to-end connection needed for DNS resolution. 
Additionally, most DNS software currently lacks support for post-quantum signatures, because no PQC algorithms have been standardised yet for DNSSEC.

Given the aforementioned issues, we custom-built our testbed to facilitate our envisaged empirical analysis.
Our testbed uses CoreDNS as a basic building block. 
CoreDNS is a DNS server, written in `Go', that has a plugin-focused architecture, making it fast and flexible.
It heavily relies on the DNS library, also written in `Go'.
As discussed above, CoreDNS is generally not used for recursive resolution (since it primarily operates as a name server) and does not offer post-quantum cryptography support. 
To address this, we developed a custom resolver plugin for CoreDNS that adds full recursive resolving functionality and enables QUIC-based connections to upstream name servers. 
We used an existing library ~\cite{githubGitHubNsmithukresolver} and modified it according to our requirements.
In contrast with the original version, our resolver library adds support for different settings (e.g., DNS-over-TLS and DNS-over-QUIC), adds a cache, and incorporates various configuration options needed for our experiments.
Using this setup, we can create an end-to-end QUIC connection between client, resolver, and name server.
To support PQC algorithms, we replaced the DNS library used by CoreDNS, as it is responsible for cryptographic operations that verify DNSSEC signatures and keys. 
Precisely, instead of using the standard `Go/crypto' library, we integrated OpenSSL with `oqs-provider', which has better support for post-quantum cryptography.
At the time of writing this article, the standard `Go/crypto' library only supports \textit{ML-KEM} and \textit{ML-DSA}, while oqs-provider supports \textit{ML-DSA-44}, \textit{P256-ML-DSA-44}, \textit{FN-DSA-512}, and many more. Therefore, replacing the DNS library in our setup enabled us to conduct experiments with a diverse set of post-quantum algorithms. 

Similarly, we also modified CoreDNS itself to facilitate experimentation with DoQ. 
The reason being that, during our development and evaluation, we noticed that DoQ behaviour was not handled correctly in native CoreDNS. 
Precisely, EDNS0 (required for DNSSEC) introduces a new resource record, OPT, that allows a requester to specify the largest UDP payload that it can effectively use in its network stack.
In DoQ, the EDNS0 UDPSize field is supposed to be ignored because QUIC is not restricted by UDP size limits.
However, we noticed that CoreDNS by default does not ignore the client-provided UDPSize value.
This means that the TC flag is set when the size of the response is larger than the UDPSIZE field set by the requester, even if QUIC is used.
This, in turn, triggers the client to retransmit the query over TCP, leading to more overhead. To circumvent this issue, we made changes to our modified version of CoreDNS that we adopted in this work (note that the aforementioned fix currently awaits official confirmation from the CoreDNS team).
Additionally, we also noticed that CoreDNS did not have 0-RTT enabled by default. 
Enabling 0-RTT depends on several factors. 
Firstly, the client needs to cache previous connections (TLS session resumption).
Secondly, the server (CoreDNS) must enable 0-RTT.
By default, CoreDNS does not support 0-RTT because it uses functions that do not support the Early Data Extension, which is essential for 0-RTT.
To enable 0-RTT, we replaced the listener functions (i.e., the functions that listen for incoming QUIC connections) with functions that support early data.
Note that 0-RTT mode can have security implications. 
For this reason, we adopt the recommendations from RFC 9250 and only allow 0-RTT for `Query' and `Notify' requests.

While incorporating all these changes, we ensured that our end-to-end test setup has QUIC support on both resolver and name server sides. 
We also ensured that name servers can sign with both post-quantum and hybrid signatures, and that the resolver can correctly verify these signatures for empirical analysis. 
Similarly, for quantum safety, we also ensured that ML-KEM (based on CRYSTALS-Kyber, FIPS 203) and AES-256-GCM are used in all experiments. 
Likewise, we also ensured in our test setup that 0-RTT can be enabled and the setup can seamlessly switch amongst different transport settings such as UDP, TCP, TLS, and QUIC for facilitating comprehensive empirical analysis.   

\begin{figure}[!htb]
    \centering
    \includegraphics[width=0.9\linewidth]{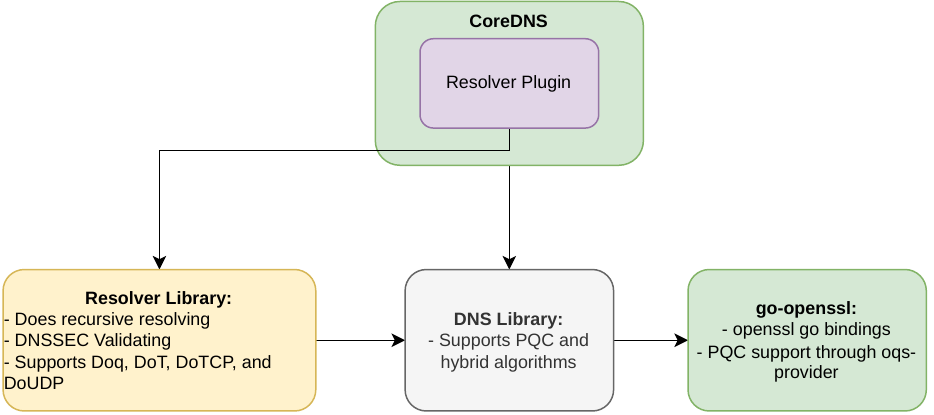}
    \caption{Overview of Core Components of Testbed}
    \label{fig:implementation-overview}
\end{figure}

An overview of our core components of our setup are shown in Figure ~\ref{fig:implementation-overview}. Note that all our code is available on \href{https://github.com/mr-torgue/pqc-coredns-testbed}{GitHub}.

\subsection{Testbed Deployment}
To conduct a realistic empirical analysis, we aimed for a deployment that closely mimics real-world DNS infrastructure. To facilitate this, we deploy elements of a typical DNS infrastructure - i.e., a root server, TLD, authoritative server, and a resolver on AWS EC2 instances at different geographical locations. 
This gives us full control over the entire setup at the cost of having only a single vantage point.
Precisely, the authoritative nameserver is hosted in Sydney, and the resolver is hosted on an AWS instance in Melbourne.
Similarly, the root server and TLD name server are also hosted in Sydney on separate AWS instances. Likewise, a separate instance in Sydney serves as the client and sends queries to the resolver. 
We opted for a dedicated client instance because home networks (for example, running the client on a personal computer) can be inconsistent - i.e., connection quality varies, and many personal devices use VPNs, which would make the measurements less reliable.
This allows us to conduct experiments under realistic network conditions with various signatures and transport options. The overview of our testbed is shown below in Figure \ref{fig:testbed-overview}.  

\begin{figure}[!htb]
    \centering
    \includegraphics[width=0.9\linewidth]{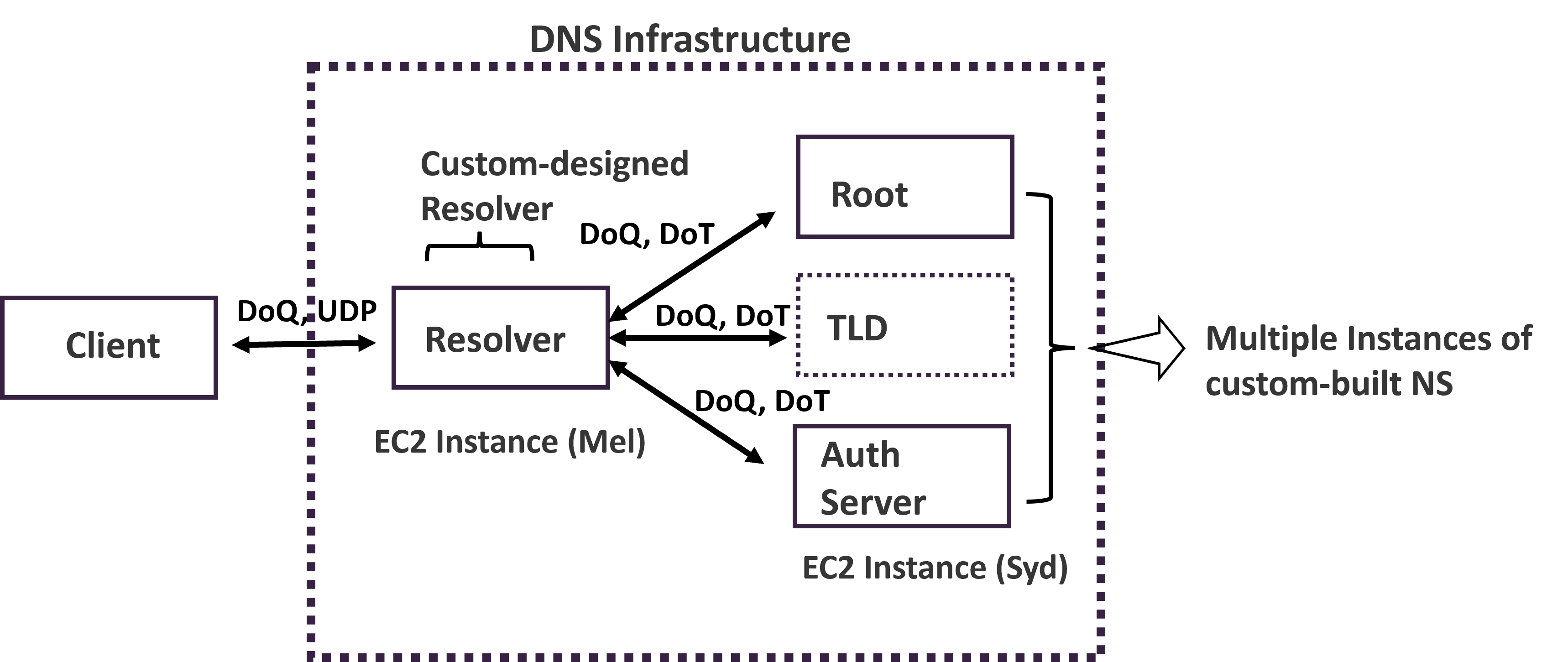}
    \caption{Overview of Deployed Testbed}
    \label{fig:testbed-overview}
\end{figure}

\section{Experimental Methodology}
\label{sec:methodology}

Using the deployed testbed mentioned above, we conduct a range of experiments by adopting various modes and settings. Unless stated otherwise, in all the experiments, the resolver uses a DNS cache.
Furthermore, a TLS cache is used as well so that features such as session resumption and 0-RTT data are available for DNS over QUIC. We refer readers to our \href{https://github.com/mr-torgue/pqc-coredns-testbed}{GitHub repository} for an overview of our experimental configuration. 

Precisely, in our experimentation, we adopt three distinct modes as described below:
\begin{itemize}
    \item \emph{NODNSSEC}: In this mode vanilla DNS is used - i.e., DNSSEC is disabled on both legs (between client and resolver, and between resolver and name servers).
    \item \emph{DNSSEC}: In this mode DNSSEC is used both between client and resolver and between resolver and nameserver.
    \item \emph{STANDARD}: In this mode DNSSEC is used between resolver and nameserver; however, the resolver returns plain DNS to the client by setting the AD flag when verification succeeds. This is the standard behaviour in most DNSSEC deployments. In this mode, the client always contacts the resolver over UDP.
\end{itemize}

For modes where DNSSEC is used, we adopt the three post-quantum signature algorithms selected by NIST--- FN-DSA (based on FALCON \cite{Falcon}), ML-DSA (based on CRYSTALS-DILITHIUM \cite{Dilithium}), and SLH-DSA (based on SPHINCS+ \cite{SPHINCS})---each and their hybrid combinations \cite{NIST_Standard}. Similarly, we also conduct experiments with classical signatures, i.e., ECDSA-P256-SHA256 and RSA-SHA256 to obtain the ground truth data and compare it against the post-quantum signatures and their hybrid combinations. 

For each of the aforementioned modes, we adopt five different experimental settings (i.e., transports) including DNS over QUIC, DNS over TLS, DNS over TCP, DNS over UDP, and DNS over UDP between client and resolver and DNS over QUIC between resolver and nameserver (STANDARD mode). This helps us to collect data with various modes and settings and perform an in-depth comparative analysis.

Under each mode and setting, we conduct a total of 1000 experiments, leading to a total of 45,000 resolution attempts. 
While conducting experiments, we ensured that the IP addresses and DNS keys of the root and TLD nameservers are pre-loaded into the resolver's cache, so that only the authoritative nameserver has to be contacted in our experiments. For conducting experiments, as described above in the testbed section, an EC2 instance deployed in Sydney acts as the client and queries the resolver using \texttt{kdig}.
We use \texttt{kdig} for all four transports, as it supports DNS over QUIC, DNS over TLS, DNS over TCP, and plain DNS over UDP from a single tool, keeping the client-side measurement path consistent across all transport options. 
Since the client and the nameserver are both located in Sydney while the resolver is located in Melbourne, the client--resolver and resolver--nameserver legs span comparable distances, so neither leg dominates the overall RTT.
Cache hits are being avoided by setting the TTL for the entries we request to $0$.

\subsubsection*{Performance Metrics}
By adopting the experimental methodology described above, we collect the following three performance metrics: round-trip time (RTT), CPU load, and memory usage.
We measure RTT from two perspectives - i.e., (i) on the client, which covers both the client--resolver and the resolver--nameserver legs, and (ii) on the resolver, which covers only the resolver--nameserver leg.
For all performance metrics, we report the average value for all experiments conducted under the same setting and mode.

To monitor CPU load and memory usage, we use `sar' (system activity reporter, part of the sysstat package). For these measurements, we use the interval $\Delta=1$ second, meaning that we collect CPU and memory data every second while our experiments are running. 
Although this data is collected at the OS level, since all experiments are conducted on the same machine with similar settings, any increase in CPU load and memory usage can be attributed to DNS resolution.
For CPU load and memory usage, we show the overall average as well as the average of the top five measurements (latter is often a more realistic indication of performance).

\section{Empirical Results}
\label{sec:results}
This section presents the results of various experiments conducted as per the methodology described above.

\subsection{Classical Signatures}
Tables \ref{tab:classical1} and \ref{tab:classical2} present the average RTT, CPU load, and memory usage across different settings (i.e., transport) and modes when using classical signatures. Note that \emph{Client RTT} refers to the total end-to-end resolution time experienced by the client. This includes the time taken for resolution between the resolver and the nameserver, as well as the duration required to send the verified response back to the client from the resolver. In contrast, \emph{Res RTT} denotes the resolution time measured specifically on the resolver. As a baseline, we compare the average results of UDP with DoQ. As is evident from the results shown in Tables \ref{tab:classical1} and \ref{tab:classical2} (first two rows of both tables), DoUDP outperforms DoQ by approximately 40\% when RTT is measured on the client. However, when the RTT is measured on the resolver, the difference between the two settings is slightly over 2 ms. Upon closer examination of the collected data, it was found that the higher client RTT observed in the case of DoQ is due to our test setup. Precisely, in our setup, 0-RTT is enabled between the resolver and the authoritative server, but not between the client and the resolver. As a result, a full TLS handshake is required in this part of the connection, which negatively affects the RTT in this scenario. To address this, we adopted the \emph{Standard} setting (i.e., UDP between the client and resolver, and DoQ between the resolver and the authoritative server). The results indicated an average RTT of 28.40 ms for RSA-SHA256 and 28.51 ms for ECDSA-P256-SHA256 when using the specified setting. In comparison, the RTT was 26.07 ms for RSA-SHA256 and 26.31 ms for ECDSA-P256-SHA256 with UDP. This reflects an increase of approximately 2ms when using DoQ. Likewise, as expected, the RTT observed in the case of DoTCP and DoTLS was much higher (see Tables \ref{tab:classical1} and \ref{tab:classical2}). 

In terms of CPU usage, DoQ adds some overhead for both RSA-SHA256 and ECDSAP256SHA256.
Both DoQ and UDP-DoQ led to higher peak CPU utilization. Precisely, the maximum CPU load of $13.38$ percent (DoQ) and $14.04$ percent (UDP-DoQ) was measured for RSA-SHA256 (vs 10.55 percent with UDP) and $13.27$ percent (DoQ) and $14.58$ percent (UDP-DoQ) were measured for ECDSA-P256-SHA256 (vs 10.66 percent with UDP), respectively.
DoT and DoTCP were roughly the same at around $9.5$ percent peak utilisation for RSA-SHA256 and $9$ percent for ECDSAP256SHA256.
A complete overview of all CPU-related results can be found in Table ~\ref{tab:classical1} for RSA and Table ~\ref{tab:classical2} for P256.

Memory usage largely stayed consistent around $20$ percent in our experiments for classical signatures with all the settings, as can be evidenced from Tables ~\ref{tab:classical1} and ~\ref{tab:classical2}.
\begin{table}[!htb]
\centering

\begin{tabular}{|l|p{1.2cm}|l|p{0.9cm}|p{0.9cm}|p{1.4cm}|p{1.4cm}|}
\hline
 
\textbf{Algorithm} & \textbf{Setting} & \textbf{Mode}  & \textbf {Client RTT (STD)} & \textbf{Res RTT (STD)} & \textbf{CPU Avg \% (Top5 Avg \%)} & \textbf{Mem Avg \% (Top 5 Avg \%)} \\ \hline
RSA-SHA256 & DoQ       & DNSSEC   & 43.3 (2.3)        & 15.74 (0.86) & 7.54 (13.38) & 20.15 (20.27)  \\ \hline
RSA-SHA256 & UDP       & DNSSEC   & 26.07 (0.98)      & 13.50 (0.71) & 6.45 (10.55) & 19.10 (19.22)   \\ \hline
RSA-SHA256 & UDP-DoQ   & Standard & 28.40 (1.57)      & 15.77 (0.98) & 8.72 (14.04) & 19.29 (19.37)    \\ \hline
RSA-SHA256 & TCP       & DNSSEC   & 51.03 (2.44)      & 25.92 (1.37) & 4.93 (9.46) & 19.73 (19.85)    \\ \hline
RSA-SHA256 & DoT       & DNSSEC   & 78.89 (5.17)      & 39.74 (2.17) & 4.39 (9.58) & 20.92 (21.22)  \\ \hline
\end{tabular}
\caption{Resolution with Classical Signature (RSA-SHA256) - Various Settings \& Modes (ms)}
\label{tab:classical1}
\end{table}

\begin{table}[!htb]
\centering

\begin{tabular}{|l|p{1.2cm}|p{1.3cm}|p{0.9cm}|p{0.9cm}|p{1.4cm}|p{1.4cm}|}
\hline
 
\textbf{Algorithm} & \textbf{Setting} & \textbf{Mode}  & \textbf {Client RTT (STD)} & \textbf{Res RTT (STD)} & \textbf{CPU Avg \% (Top5 Avg \%)} & \textbf{Mem Avg \% (Top 5 Avg \%)} \\ \hline
ECDSA-P256-SHA256 & DoQ       & DNSSEC   & 43.46 (2.04)      & 15.97 (0.88) & 7.96 (13.27) & 19.89 (19.96) \\ \hline
ECDSA-P256-SHA256 & UDP       & DNSSEC   & 26.31 (1.29)      & 13.75 (0.76)  & 6.78 (10.66) & 19.10 (19.23) \\ \hline
ECDSA-P256-SHA256 & UDP-DoQ   & Standard & 28.51 (1.39)      & 15.94 (0.80) & 9.09 (14.58) & 19.29 (19.37)  \\ \hline
ECDSA-P256-SHA256 & TCP       & DNSSEC   & 51.30 (2.21)      & 26.19 (1.41) & 4.86 (8.20) & 20.65 (20.72) \\ \hline
ECDSA-P256-SHA256 & DoT       & DNSSEC   & 78.53 (3.27)      & 39.75 (2.12) & 4.26 (9.22) & 20.92 (21.22)   \\ \hline
\end{tabular}
\caption{Resolution with Classical Signature (ECDSAP256SHA256) - Various Settings \& Modes (ms)}
\label{tab:classical2}
\end{table}

\subsection{Post-Quantum Signatures}
Tables \ref{tab:pq1} - \ref{tab:pq3} present the average RTT on both client and resolver, CPU load, and memory usage, with various settings (i.e., transport) and modes when post-quantum signatures are adopted in our testbed. 
In our baseline comparison of UDP vs DoQ, we observed that, for all PQC algorithms, RTT with UDP is higher than with DoQ (unlike what we observed with classical algorithms). 
This is expected, because these PQC algorithms have much larger keys and signatures than their classical counterparts. This forces the standard DNS protocol to fall back to TCP, thereby negatively impacting the performance. In \emph{Standard} mode, where we used UDP between the client and resolver and DoQ between the resolver and authoritative server with 0-RTT, the client's resolution time was significantly reduced to around 30 ms. Conducting a close comparison of this RTT with that observed in the case of classical signatures (e.g., ECDSAP256SHA256, see Table \ref{tab:classical2}), it is evident that the RTT with post-quantum signatures in the standard setting is merely 4ms higher than the classical signature in standard DNS. This is a significant improvement over the RTT observed in the case of post-quantum signatures with UDP (i.e., standard DNS with TCP fallback) and suggests the efficacy of DoQ in 0-RTT for post-quantum DNSSEC. As can be seen in Table \ref{tab:pq3}, client RTT in the case of SLH-DSA-SHA2-128S with \emph{Standard} mode is much higher, which can be attributed to the large signature size of SLH-DSA-SHA2-128S. Similarly, as observed previously in the case of classical signatures, client RTT with DoTCP and DoTLS is significantly higher (see Tables \ref{tab:pq1} - \ref{tab:pq3}). 

As observed in the case of classical signatures, DoQ leads to an overhead in terms of CPU usage when post-quantum signatures are adopted. Both DoQ and UDP-DoQ modes lead to high CPU usage compared with UDP. For example, for FN-DSA, the peak CPU usage was measured to be 15.86 percent with UDP-DoQ vs 11.70 percent with UDP. Likewise, a similar trend is observed in the case of ML-DSA-44 and SLH-DSA-SHA2-128S. The detailed CPU measurements are shown in Tables \ref{tab:pq1} - \ref{tab:pq3}. Similarly, as observed before in the case of classical signatures, memory usage stays consistent with post-quantum signatures for all analysed settings.  

\begin{table}[!htb]
\centering
\begin{tabular}{|l|p{1.2cm}|p{1.3cm}|p{0.9cm}|p{0.9cm}|p{1.4cm}|p{1.4cm}|}
\hline
 
\textbf{Algorithm} & \textbf{Setting} & \textbf{Mode}  & \textbf {Client RTT (STD)} & \textbf{Res RTT (STD)} & \textbf{CPU Avg \% (Top5 Avg \%)} & \textbf{Mem Avg \% (Top 5 Avg \%)} \\ \hline
FN-DSA-512 & DoQ       & DNSSEC   & 45.66 (2.30)   & 18.05 (1.08) & 9.27 (15.08) & 19.99 (20.09)  \\ \hline
FN-DSA-512 & UDP       & DNSSEC   & 53.56 (1.89)      & 40.99 (1.76)   & 5.97 (11.70) & 19.89 (20.20)\\ \hline
FN-DSA-512 & UDP-DoQ   & Standard & 30.62 (1.61)      & 18.06 (1.28)   & 10.67 (15.86) & 19.18 (19.35)\\ \hline
FN-DSA-512 & TCP       & DNSSEC   & 51.14 (2.36)      & 28.06 (1.43)   & 6.10 (11.59) & 19.34 (19.63)\\ \hline
FN-DSA-512 & DoT       & DNSSEC   & 80.70 (3.42)      & 41.81 (2.21)   & 4.71 (10.96) & 19.43 (19.51)\\ \hline
\end{tabular}
\caption{Resolution with Post-Quantum Signature (FN-DSA) - Various Settings \& Modes (ms)}
\label{tab:pq1}
\end{table}

\begin{table}[!htb]
\centering
\begin{tabular}{|l|p{1.2cm}|p{1.3cm}|p{0.9cm}|p{0.9cm}|p{1.4cm}|p{1.4cm}|}
\hline
 
\textbf{Algorithm} & \textbf{Setting} & \textbf{Mode}  & \textbf {Client RTT (STD)} & \textbf{Res RTT (STD)} & \textbf{CPU Avg \% (Top5 Avg \%)} & \textbf{Mem Avg \% (Top 5 Avg \%)} \\ \hline
ML-DSA-44   & DoQ       & DNSSEC   & 44.12 (2.79)      & 16.48 (1.01)   & 5.71 (14.84) & 19.89 (20.20)\\ \hline
ML-DSA-44   & UDP       & DNSSEC   & 64.75 (2.55)      & 39.47 (1.68)   & 5.29 (12.07) & 21.29 (22.08)\\ \hline
ML-DSA-44   & UDP-DoQ   & Standard & 29.00 (1.38)      & 16.38 (0.83)   & 9.29 (14.24) & 18.94 (19.07)\\ \hline
ML-DSA-44   & TCP       & DNSSEC   & 51.78 (2.46)      & 26.66 (1.57) & 5.12 (10.28) & 19.29 (19.90)  \\ \hline
ML-DSA-44   & DoT       & DNSSEC   & 78.77 (2.97)      & 40.21 (2.17) & 5.14 (20.50) & 19.20 (20.27) \\ \hline
\end{tabular}
\caption{Resolution with Post-Quantum Signature (ML-DSA-44) - Various Settings \& Modes (ms)}
\label{tab:pq2}
\end{table}

\begin{table}[!htb]
\centering

\begin{tabular}{|l|p{1.2cm}|p{1.3cm}|p{0.9cm}|p{0.9cm}|p{1.4cm}|p{1.4cm}|}
\hline
 
\textbf{Algorithm} & \textbf{Setting} & \textbf{Mode}  & \textbf {Client RTT (STD)} & \textbf{Res RTT (STD)} & \textbf{CPU Avg \% (Top5 Avg \%)} & \textbf{Mem Avg \% (Top 5 Avg \%)} \\ \hline
SLH-DSA-SHA2-128S & DoQ       & DNSSEC   & 59.91 (2.35)      & 32.45 (1.58)   & 8.57 (14.22) & 19.62 (20.06) \\ \hline
SLH-DSA-SHA2-128S & UDP       & DNSSEC   & 80.20 (4.49)      & 54.92 (2.43)   & 6.08 (12.09) & 20.33 (21.22)\\ \hline
SLH-DSA-SHA2-128S & UDP-DoQ   & Standard & 45.01 (2.25)      & 32.44 (1.99)   & 9.73 (17.51) & 19.46 (19.82)\\ \hline
SLH-DSA-SHA2-128S & TCP       & DNSSEC   & 67.06 (2.54)      & 41.88 (2.08)  & 5.84 (11.97) & 19.15 (20.10)\\ \hline
SLH-DSA-SHA2-128S & DoT       & DNSSEC   & 94.50 (3.74)      & 55.70 (2.88) & 5.39 (11.28) & 19.52 (20.42)  \\ \hline
\end{tabular}
\caption{Resolution with Post-Quantum Signature (SLH-DSA-SHA2-128S) - Various Settings \& Modes (ms)}
\label{tab:pq3}
\end{table}

\subsection{Hybrid Signatures}

Tables \ref{tab:hy1} - \ref{tab:hy3} show the average RTT on both the client and resolver, CPU usage, and memory utilisation when using hybrid combinations of post-quantum signatures with P256. Note that this analysis was conducted before recent concerns about AI-related issues with classical algorithms were revealed. However, we anticipate that the results presented in this section would scale accordingly - for example, for P384. As observed previously, in the baseline comparison of DoQ with UDP, although the RTT on the client in the case of DoQ is better as compared with UDP (due to TCP fallback of the standard DNS protocol), it is significantly higher than that measured on the resolver. In line with our previous experiments, herein, client RTT for hybrid combinations of FN-DSA and ML-DSA-44 in \emph{Standard} mode (i.e., UDP between client and resolver and DoQ between resolver and authoritative server) improves significantly and gets sufficiently close to what was observed in the case of classical signatures with standard DNS. For example, when we compare the client RTT of these two hybrid signatures (i.e., FN-DSA and ML-DSA-44) with that of ECDSA-P256-SHA256 with UDP (see Table \ref{tab:classical2}), the increase in RTT is just around 4.5ms, thereby demonstrating that RTT is sufficiently close to the pre-quantum level. This is a significant improvement as compared with standard DNS (i.e., UDP with TCP fallback) in terms of performance, while also offering the security benefits of post-quantum signatures and QUIC (with all the incorporated quantum safety). When the client RTT for hybrid signatures is compared with that for post-quantum signatures alone, the difference is almost negligible. For example, average client RTT for the hybrid combination of FN-DSA is 31.19ms (in standard mode) as compared with 30.62 in the case of FN-DSA alone (in standard mode) - i.e., an increase of merely 0.57ms on average is noted. A similar observation is made in the case of ML-DSA. This suggests that, in terms of performance, hybrid signatures have almost negligible impact on RTT as compared with post-quantum signatures alone, while offering the security benefits of hybrid signatures. As observed in previous experiments, the client RTT in the case of the hybrid combination of SLH-DSA-SHA2-128S is much higher compared with that of FN-DSA and ML-DSA-44 (see Tables \ref{tab:hy1} - \ref{tab:hy3}), which is again attributed to the large signature size of SLH-DSA-SHA2-128S. Similarly, as before, client RTT in the case of DoTCP and DoTLS is much higher compared with DoQ (see Tables \ref{tab:hy1} - \ref{tab:hy3}).

As noted previously, an increase in CPU usage was observed for hybrid signatures when DoQ is adopted, similar to what was observed in the case of classical and post-quantum signatures. For example, in the case of P256\(-\)FN-DSA-512, the peak CPU usage for UDP-DoQ was 16.59 percent vs 11.71 percent for UDP. However, when compared with post-quantum signatures alone, the increase was not significant (e.g., 15.86 with FN-DSA-512 vs 16.59 with P256\(-\)FN-DSA-512 - see details in Tables \ref{tab:pq1} and \ref{tab:hy1}). A similar trend was observed for hybrid combinations of ML-DSA-44 and SLH-DSA-SHA2-128S. Detailed measurements of CPU load and memory usage for hybrid combinations are shown in Tables \ref{tab:hy1} - \ref{tab:hy3}. As in the previous two cases (i.e., classical and post-quantum signatures), the memory usage mostly stays consistent for hybrid combinations with different settings and modes (see Tables \ref{tab:hy1} - \ref{tab:hy3}).  

\begin{table}[!htb]
\centering
\begin{tabular}{|l|p{1.2cm}|p{1.3cm}|p{0.9cm}|p{0.9cm}|p{1.4cm}|p{1.4cm}|}
\hline
 
\textbf{Algorithm} & \textbf{Setting} & \textbf{Mode}  & \textbf {Client RTT (STD)} & \textbf{Res RTT (STD)} & \textbf{CPU Avg \% (Top5 Avg \%)} & \textbf{Mem Avg \% (Top 5 Avg \%)} \\ \hline
P256\_FN-DSA-512 & DoQ       & DNSSEC   & 45.66 (2.11)      & 18.88 (1.02) & 7.18 (15.46) & 20.04 (20.20) \\ \hline
P256\_FN-DSA-512 & UDP       & DNSSEC   & 54.24 (1.92)      & 41.66 (1.66) & 6.25 (11.71) & 19.23 (19.35) \\ \hline
P256\_FN-DSA-512 & UDP-DoQ   & Standard & 31.19 (1.61)      & 18.61 (1.00) & 10.81 (16.59)   & 18.91 (18.99)\\ \hline
P256\_FN-DSA-512 & TCP       & DNSSEC   & 53.82 (2.05)      & 28.75 (1.46) & 6.61 (11.90)& 19.30 (19.45) \\ \hline
P256\_FN-DSA-512 & DoT       & DNSSEC   & 81.22 (3.42)      & 42.33 (2.09) & 5.47 (10.79) & 18.95 (19.10)   \\ \hline
\end{tabular}
\caption{Resolution with Hybrid Signatures (P256\(+\)FN-DSA-512) - Various Settings \& Modes (ms)}
\label{tab:hy1}
\end{table}

\begin{table}[!htb]
\centering

\begin{tabular}{|l|p{1.2cm}|p{1.3cm}|p{0.9cm}|p{0.9cm}|p{1.4cm}|p{1.4cm}|}
\hline
 
\textbf{Algorithm} & \textbf{Setting} & \textbf{Mode}  & \textbf {Client RTT (STD)} & \textbf{Res RTT (STD)} & \textbf{CPU Avg \% (Top5 Avg \%)} & \textbf{Mem Avg \% (Top 5 Avg \%)} \\ \hline
P256\_ML-DSA-44 & DoQ       & DNSSEC   & 46.39 (1.94)      & 16.48 (1.01) & 10.02 (15.96) & 19.93 (20.16) \\ \hline
P256\_ML-DSA-44 & UDP       & DNSSEC   & 66.78 (2.19)      & 41.75 (1.68)  & 7.34 (23.51) & 19.74 (21.52) \\ \hline
P256\_ML-DSA-44 & UDP-DoQ   & Standard & 31.74 (2.32)      & 19.07 (1.65) & 10.67 (16.93)  & 19.20 (19.23)\\ \hline
P256\_ML-DSA-44 & TCP       & DNSSEC   & 54.10 (2.18)      & 29.07 (1.54) & 6.06 (12.07) & 19.27 (19.40) \\ \hline
P256\_ML-DSA-44 & DoT       & DNSSEC   & 81.59 (3.98)      & 42.74 (2.38) & 5.47 (10.94) & 19.34 (19.88)  \\ \hline
\end{tabular}
\caption{Resolution with Hybrid Signatures (P256\(+\)ML-DSA-44) - Various Settings \& Modes (ms)}
\label{tab:hy2}
\end{table}

\begin{table}[!htb]
\centering

\begin{tabular}{|l|p{1.2cm}|p{1.3cm}|p{0.9cm}|p{0.9cm}|p{1.4cm}|p{1.4cm}|}
\hline
 
\textbf{Algorithm} & \textbf{Setting} & \textbf{Mode}  & \textbf {Client RTT (STD)} & \textbf{Res RTT (STD)} & \textbf{CPU Avg \% (Top5 Avg \%)} & \textbf{Mem Avg \% (Top 5 Avg \%)} \\ \hline
P256\_SLH-DSA-SHA2-128S & DoQ       & DNSSEC   & 60.20 (2.75)      & 32.64 (1.63)  & 8.95 (15.21) & 19.13 (19.66)\\ \hline
P256\_SLH-DSA-SHA2-128S & UDP       & DNSSEC   & 80.03 (2.64)      & 54.87 (2.17) & 6.28 (11.89) & 19.83 (20.42) \\ \hline
P256\_SLH-DSA-SHA2-128S & UDP-DoQ   & Standard & 45.30 (2.08)      & 32.71 (1.86) & 9.86 (14.63)  & 19.24 (19.77)\\ \hline
P256\_SLH-DSA-SHA2-128S & TCP       & DNSSEC   & 67.36 (2.84)      & 42.17 (2.21) & 6.06 (12.07)  & 19.40 (20.27)\\ \hline
P256\_SLH-DSA-SHA2-128S & DoT       & DNSSEC   & 94.80 (4.41)      & 56.04 (3.14) & 5.47 (10.94) & 19.33 (19.85) \\ \hline
\end{tabular}
\caption{Resolution with Hybrid Signatures (P256\(+\)SLH-DSA-SHA2-128S) - Various Settings \& Modes (ms)}
\label{tab:hy3}
\end{table}

\subsection{No Signatures}
Table \ref{tab:ns} presents the results (RTT, CPU load, and memory usage) when vanilla DNS (i.e., NODNSSEC mode) is adopted in our testbed. This helps compare the RTT of DNS in standard mode with that of DNSSEC with post-quantum and hybrid signatures. As shown in Table \ref{tab:ns}, client RTT is lowest when UDP is used. However, in standard mode (i.e., UDP between client and resolver and DoQ between resolver and authoritative server), client RTT with vanilla DNS is merely 1.67ms higher as compared with that in the case of UDP (i.e., 27.98ms vs 25.62ms, see Table \ref{tab:ns}). Compared with the client RTT of hybrid signatures, e.g., P256-FN-DSA-512, the difference is less than 5 ms in standard mode (i.e., the client RTT for clients using hybrid signatures in standard mode is only 4-5 ms higher than for those using vanilla DNS in standard mode). This shows the effectiveness of hybrid signatures with DoQ for resolution by indicating that the client RTT with hybrid signatures is only 4-5ms higher compared to vanilla DNS. Our earlier observations of higher RTT with DoTCP and DoTLS stay consistent in this case as well - i.e., both these settings (i.e., transport) lead to much higher average RTT.

In terms of CPU usage, a similar overhead was observed in this case as well when DoQ was used. As observed in previous experiments, memory utilisation stays consistent and is only fractionally less than what was observed in cases when DNSSEC is enabled (see details in Table \ref{tab:ns}).  

\begin{table}[!htb]
\centering

\begin{tabular}{|l|p{1.2cm}|l|p{0.9cm}|p{0.9cm}|p{1.4cm}|p{1.4cm}|}
\hline
 
\textbf{Algorithm} & \textbf{Setting} & \textbf{Mode}  & \textbf {Client RTT (STD)} & \textbf{Res RTT (STD)} & \textbf{CPU Avg \% (Top5 Avg \%)} & \textbf{Mem Avg \% (Top 5 Avg \%)} \\ \hline
NA        & DoQ       & NODNSSEC & 42.52 (1.63)      & 15.12 (0.76) & 3.57 (7.94)  & 18.76 (18.88)\\ \hline
NA        & UDP       & NODNSSEC & 25.62 (1.01)      & 13.06 (0.72) & 1.28 (4.75) & 19.30 (19.33)  \\ \hline
NA        & UDP-DoQ   & NODNSSEC & 27.98 (1.76)      & 15.36 (1.30) & 2.88 (6.32)  & 18.88 (18.92)\\ \hline
NA        & TCP       & NODNSSEC & 50.50 (2.12)      & 25.40 (1.37)  & 1.87 (15.13) & 18.84 (20.16)\\ \hline
NA        & DoT       & NODNSSEC & 77.82 (3.02)      & 39.14 (2.13) & 1.61 (6.37) & 18.93 (19.08)  \\ \hline
\end{tabular}
\caption{Resolution with Vanilla DNS (No Signatures) - Various Settings \& Modes (ms)}
\label{tab:ns}
\end{table}

\section{Discussion}
\label{sec:discussion}
This section discusses the results contained in the previous section and presents a security analysis of our approach along with the limitations.

\subsection{Performance}


As per the results contained in the previous section, our empirical analysis suggests that UDP-DoQ performs better, specifically in terms of RTT, comparatively with UDP (i.e., standard DNS with TCP fallback). For example, for a hybrid combination of FN-DSA-512, the resolution time measured on the client in the UDP-DoQ setting was approximately 43\% faster as compared with standard DNS (i.e., UDP with TCP fallback). In the case of a hybrid combination of ML-DSA-44, the advantage increased further - i.e., P256\(-\)ML-DSA-44 with UDP-DoQ was approximately 57\% faster compared with UDP. When hybrid combinations in the UDP-DoQ setting are compared with post-quantum signatures alone, it was observed that the increase in resolution time is almost negligible. For example, when FN-DSA-512 is used in the UDP-DoQ setting, the average RTT on the client was measured to be 30.62ms vs 31.19ms for the hybrid combination of FN-DSA-512 under the same setting (i.e., an increase of only 2\%). Similarly, in the case of the hybrid combination ML-DSA-44, the increase in average RTT is around 8\% compared with ML-DSA-44 alone. Additionally, the average resolution time with hybrid signatures (e.g., P256\(-\)FN-DSA-512) in the UDP-DoQ setting stays within 4-5 ms of the average resolution time measured with classical signatures and vanilla DNS (i.e., without DNSSEC) in the standard DNS protocol. This demonstrates the effectiveness of hybrid signatures (e.g., P256-FN-DSA-512) in the UDP-DoQ setting with 0-RTT enabled, particularly regarding resolution time for the post-quantum era.

While the average resolution time is better with UDP-DoQ, it comes at the cost of higher CPU usage (see results in the previous section). For example, for a hybrid combination of FN-DSA-512, the average of five peak CPU measurements was 16.59 percent vs 11.71 percent in the case of UDP with TCP fallback. One plausible reason for this increase could be the fast resolution time in the case of DoQ. This leads to resolving more queries per second, resulting in an increase in CPU usage.

In terms of memory usage, no significant difference was noted between DoQ and UDP in any mode and adopted signatures. For example, in the case of a hybrid combination of FN-DSA-512, the average of five peak memory measurements with UDP-DoQ was almost the same as that observed in the case of UDP, i.e., with TCP fallback (e.g., see Table \ref{tab:hy1} as a representative example).

The above discussion suggests the efficacy of hybrid signatures (e.g., P256\(-\)FN-DSA-512) in UDP-DoQ. The reason is that the hybrid combination in the UDP-DoQ setting does not impact RTT compared with post-quantum signatures alone. Similarly, their resolution time is often sufficiently close to the average resolution time observed in the case of classical signatures or even with no signatures (i.e., vanilla DNS) in the standard DNS protocol. Last but not least, the resolution time in the case of UDP-DoQ is significantly better than with UDP (e.g., 43\% faster in case of a hybrid combination of FN-DSA-512). However, this advantage comes with an overhead in terms of increased CPU usage with the UDP-DoQ setting, which in itself can potentially be attributed to faster resolution with DoQ.   

\subsection{Security Analysis}
The use of hybrid signatures offers security benefits. It will offer protection not only against quantum threats through the use of quantum-safe signatures but also against any unknown vulnerabilities found in newly crafted quantum-safe algorithms that could be exploited using classical computers. Similarly, the usage of DoQ between the resolver and the authoritative server offers `confidentiality' as well as `integrity' and `authenticity' offered through signatures. Likewise, the use of ML-KEM in our setup and the adoption of AES-256-GCM also ensure quantum safety in DoQ.   

However, the use of 0-RTT (as done in our experiments) is not without risk.
Early data lacks forward secrecy, as it is encrypted solely with keys derived from the provided PSK, and there are no guarantees against replay attacks between connections~\cite{rfc9846}.
An on-path attacker can record and replay early data to the server. In DNS, a replayed query may trigger outgoing queries by a recursive resolver, the observation of which allows an adversary to infer the queried name~\cite{rfc9250}.

There are several measures that can be taken to safeguard against the risks mentioned above.
TLS~1.3 limits the replay of early data to a narrow window, and RFC~9250 restricts 0-RTT data to replayable transactions, i.e., those with OPCODE QUERY or NOTIFY. Non-replayable transactions must be queued until the handshake completes or rejected with the Extended DNS Error Code ``Too Early'' (or the connection must be closed).
Servers should implement the anti-replay mechanisms specified for TLS~1.3, and clients should use resumption tickets only once and refrain from resuming a session once their connectivity has changed, as reused tickets are linkable and allow tracking of clients across sessions~\cite{rfc9250}.

\subsection{Limitations}
With all the benefits listed above, DoQ incurs a notable size overhead. 
QUIC requires datagrams carrying initial packets to be padded to at least 1,200 bytes. 
This padding causes a single DoQ query transaction to be about 4444 bytes of IP payload (on average), compared to 122~bytes for a typical DoUDP query, 2163~bytes for DNS-over-HTTPS, and 1522~bytes for DNS-over-TLS~\cite{Kosek_DNS_QUIC}.
Until a client's address is validated, a QUIC server must not send more than three times the number of bytes it has received~\cite{rfc9000}. 
If the resolver's certificate does not fit within this amplification budget, the handshake is prolonged by one round trip, an effect observed for roughly 40\% of DoQ measurements before session resumption was applied~\cite{Kosek_DNS_QUIC}.

Furthermore, as discussed before, we measured CPU load and memory usage at the system level.
Since the system is only used for running CoreDNS, the collected data apparently accurately captures the impact of our experiments in different modes and settings.
However, an alternative option could be to capture these metrics at the process level (e.g., isolate the CoreDNS process and measure its impact alone). A comparison of existing data with process-level measurements will help identify any discrepancies and assist in evaluating the actual impact of different modes and settings on resolution.

\section{Conclusion}
\label{sec:conclusion}
This paper investigates DoQ for adoption in the post-quantum era. Particularly, we analyse DoQ adoption in the `resolver to authoritative server' scenario. To this end, we first built a custom testbed that offers QUIC support on both sides (i.e., resolver and authoritative server), allows switching among various settings (i.e., transport), and supports different application-layer signature modes (i.e., within DNSSEC). Our thorough analysis indicates that DoQ with 0-RTT enabled provides faster resolution times than standard DNS over UDP with any DNSSEC signature. Specifically, when hybrid signatures are used, the improvement in average resolution time with the UDP-DoQ setting is between 43\% - 57\% compared to using UDP with a TCP fallback. Additionally, the impact of adopting hybrid signatures in terms of resolution time is negligible as compared with post-quantum signatures alone. Similarly, the resolution time for hybrid signatures with the UDP-DoQ setting is comparable to that observed with classical signatures or even with no signatures over UDP (an average increase of only 4-5ms is noted). Likewise, the adoption of DoQ does not lead to any increased memory usage. However, the aforementioned advantage comes with an added overhead in terms of CPU load, which can be attributed to faster resolution in the case of QUIC. We aim to investigate this issue further in the future.

As per the above discussion, this article helps answer the following research questions mentioned in Section \ref{intro}.
\begin{itemize}
    \item \emph{RQ \# 1, RQ \# 2:} In terms of resolution time and memory usage, DoQ is a viable alternative to standard DNS with TCP fallback for handling larger response messages. However, our analysis indicates that it incurs a CPU overhead. Further investigation is needed to understand the reasons behind this and to determine how it can be alleviated.
    \item \emph{RQ \# 3:} Our analysis indicates that hybrid signatures with DoQ do not significantly increase resolution time, CPU usage, or memory consumption. On average, the performance metrics remain consistent with those of post-quantum signatures and are even comparable to those of classical signatures or vanilla DNS (i.e., without DNSSEC).
\end{itemize}

It is noteworthy that the adoption of DoQ between resolver and authoritative server offers additional security benefits of confidentiality on top of security properties offered by DNSSEC (i.e., at the application layer). An efficient resolution in terms of resolution time further establishes its efficacy for adoption in the post-quantum era, as evidenced through the empirical analysis conducted in this paper. 
Our code and data can be found on \href{https://github.com/mr-torgue/pqc-coredns-testbed}{GitHub}.

\printbibliography

\end{document}